\documentclass[11pt]{article}

\usepackage[margin=1in]{geometry}
\usepackage{amsmath,amssymb}
\usepackage{graphicx}
\usepackage{booktabs}
\usepackage{tabularx}
\usepackage{enumitem}
\usepackage{placeins}
\usepackage{float}
\usepackage[colorlinks=true,linkcolor=blue,citecolor=blue,urlcolor=blue]{hyperref}
\usepackage{natbib}
\setcitestyle{numbers,square}

\newcommand{\Chat}{\widehat{C}}
\newcommand{\Lhat}{\widehat{L}}

\title{\textbf{A Consolidated Cost-Latency Decision Framework for LLM Deployments}}
\author{Vincent Guarnieri}
\date{\today}

\begin{document}
\maketitle

\begin{abstract}
Organizations deploying large language models face a recurring decision: whether to acquire inference capacity on demand or as reserved throughput. In practice, teams argue this decision through a scattered vocabulary of cost-per-token, utilization, throughput guarantees, throttling, and break-even analysis; they evaluate most of it in isolation and mostly default to cost. Two things stand out. Most of the properties people use to justify a deployment choice aren't separate objectives at all: their real effect always comes down to cost or latency. And because the cost savings reserved capacity promises are often smaller than assumed, sometimes disappearing even at full utilization, latency, not savings, is usually what justifies reserving capacity. Building on these two observations, we propose a consolidated decision framework that combines a normalized cost term and a normalized latency term into a single deterministic score, where the latency term is itself a weighted blend across latency percentiles and, when more than one is in play, across latency metrics. One weight decides \emph{how much} latency matters relative to cost. A second, nested pair of weights decides \emph{which} latency matters: which percentile (typical, busy-period, tail), and, when more than one latency metric is in play, which metric. Set the latency weight to zero and the framework collapses back to a cost-only break-even. We define the normalization and weighting scheme in full, analyze how the resulting decision boundary shifts with utilization and with how much weight a team puts on latency, and work through four illustrative deployment scenarios spanning batch, internal, interactive, and cost-premium edge-case workloads. The goal here is a common, explainable structure for a decision that teams currently make in inconsistent, hard-to-compare ways, not a claim that one deployment mode is universally better.
\end{abstract}

\section{Introduction}

\subsection{Motivation}

Large language model deployment has moved from research prototype to sustained production load. Along with it, the question of how to acquire inference capacity has become a routine but important decision. Providers offer a small commercial menu: pay-as-you-go pricing (on-demand), or a fixed amount of reserved throughput that a team purchases ahead of time for a flat recurring fee. These options differ in price, but they also differ in how they behave under load. That second difference is usually where the real disagreement sits. In practice, teams consider latency, just not the way they consider cost. It tends to show up as a binary gate (``if you need guaranteed latency, buy reserved'') rather than as a quantity they weigh against price. When that gate says latency isn't the deciding factor, the rest of the decision is often a spreadsheet comparison of monthly cost or a break-even-utilization calculation, with latency never actually entering the same calculation as a number that teams could trade off.

That ordering is backward for a large share of real deployments. Teams frequently move to reserved capacity because on-demand latency degraded during peak hours, not because reserved was cheaper. Cost-side writeups often don't mention that the switch was largely about tail behavior under load, crediting the decision to savings that weren't actually the reason. There is, at present, no simple way to put cost and latency side by side and say explicitly which one drove the decision and by how much.

We argue that this fragmentation is unnecessary. Most of the properties people invoke when arguing for one deployment mode over another (guaranteed throughput, reduced throttling, and dedicated capacity) collapse into one of two measurable outcomes: cost or latency. If that reduction holds, a decision framework only needs to combine those two outcomes explicitly, in a way that is repeatable across teams and workloads, rather than relying on whichever one happens to be easiest to calculate.

As products and internal tools are increasingly built directly on LLMs, companies are paying closer attention to what that usage costs. As a result, the choice between deployment modes has become a recurring business decision that teams revisit often. A framework for making that decision needs to be simple and accurate enough to use repeatedly.

This paper offers just that: a deterministic framework that combines normalized cost with percentile-weighted latency, built on the two observations above.

\subsection{Contributions}

This paper makes four primary contributions:

\begin{enumerate}[leftmargin=*]
  \item \textbf{A reduction.} Deployment characteristics that vendors commonly sell as independent benefits (throughput guarantees, reduced throttling, dedicated capacity, and capacity guarantees) are really mechanisms whose effect shows up as cost or latency. Those two are the natural decision axes (Section~\ref{sec:motivation}).
  \item \textbf{A consolidated decision framework.} We define a configurable \emph{DecisionScore} as a weighted combination of normalized cost and normalized latency, $S = \delta\Chat + \alpha\Lhat$ with $\delta+\alpha=1$, that ranks candidate deployments and is fully reproducible from its inputs (Section~\ref{sec:framework}).
  \item \textbf{A percentile- and metric-weighted latency model.} We model the latency term as a weighted composition over latency percentiles and, when more than one latency metric is in play, over those metrics as well: $\Lhat = \sum_k \beta_k \cdot \text{PercentileNorm}_k$ with $\sum_k \beta_k = 1$, separating \emph{how much} latency matters from \emph{which} percentile and \emph{which} metric matter (Section~\ref{sec:framework}).
  \item \textbf{An analysis of decision regimes.} We describe how the preferred deployment varies with utilization, latency sensitivity, workload shape, and percentile priority, and show that a latency preference can favor reserved capacity well before the pure-cost break-even point arrives (Section~\ref{sec:analysis}).
\end{enumerate}

This framework doesn't optimize its way to a universally best deployment, and it doesn't claim one capacity mode is generally better than the other. What it gives you is a way to state a deployment preference and compare options consistently, so you can write down the reasoning behind a choice instead of arguing about it informally.

\section{Observations and Problem Motivation}
\label{sec:motivation}

\subsection{Current deployment evaluation approaches}

Deployment evaluations today draw on a fragmented toolkit. Most of what exists is ad hoc, vendor-specific, utilization-specific, or workload-specific rather than general, and therefore not easily reusable. On the cost side, teams look at cost per token, cost per reserved unit, reserved throughput or capacity, and utilization (average, peak, and consistency), using those numbers to price out reserved against on-demand and see whether switching would actually save money. On the latency side, teams look at TTFT across percentiles, TTLT, time-between-tokens, and 429/throttling rates, using those to see whether an option would reduce latency at the percentiles that matter for the workload. Each metric is individually sound, and we build on all of them. The limitation is integration: each evaluates a single facet, teams usually handle latency on a separate track if they handle it quantitatively at all, and there is no common structure for combining the pieces into one comparison.

That integration gap is also where subjectivity creeps in. In practice, teams often default to reserved capacity whenever they treat guaranteed latency as a must-have, without weighing whether the latency gained is worth the extra cost, because there is no shared structure to weigh it against. Teams care about latency. There's no common, reproducible way to evaluate cost and latency \emph{together}, which pushes most write-ups toward treating one of the two as the real decision and the other as a footnote.

\subsection{The economic impact of latency}

Treating latency as if it has no economic effect is a modeling error, not a simplification. This paper treats latency as more than a user-experience metric: it carries direct economic consequences, which is what makes it comparable to cost. A few hundred extra milliseconds, multiplied across a large volume of requests, moves revenue, retention, and user satisfaction. Slower responses lengthen the time employees and downstream systems spend waiting on a model, which reduces the effective throughput of whatever process consumes the output. In user-facing settings, added latency depresses engagement and completion rates, and it costs you customers who either leave outright or who stay but leave a bad review and don't come back. None of these effects are hypothetical; they are the reasons teams informally give for reserving capacity. Cost and latency are therefore not fully independent axes: latency degradation turns into cost, and cost-driven under-provisioning spills into latency.

\subsection{Why most deployment benefits collapse into cost or latency}
\label{sec:collapse}

Vendors and practitioners describe capacity options through a list of benefits: guaranteed throughput, reduced throttling, dedicated (uncontended) capacity, performance guarantees, and budget predictability. Each is an intermediate mechanism rather than an end goal, and each resolves into one of two observable outcomes.

\begin{itemize}[leftmargin=*]
  \item \emph{Guaranteed throughput} reduces queueing, and reduced queueing lowers latency.
  \item \emph{Reduced throttling} reduces rejections and retries, which lowers latency.
  \item \emph{Dedicated capacity} reduces contention, which lowers and stabilizes latency, especially at the tail.
  \item \emph{Performance guarantees} reduce variance, which improves latency consistency.
  \item \emph{Budget predictability}, a flat, known monthly bill instead of a usage-driven one. A team that wants a predictable bill can just cap on-demand usage at a fixed ceiling, which produces a constant maximum cost with no reserved commitment. Therefore, budget predictability isn't a real reserved-versus-on-demand tradeoff. It resolves into cost too, just through capping spend instead of signing a reserved contract.
\end{itemize}

\begin{figure}[htbp]
  \centering
  \includegraphics[width=0.92\textwidth]{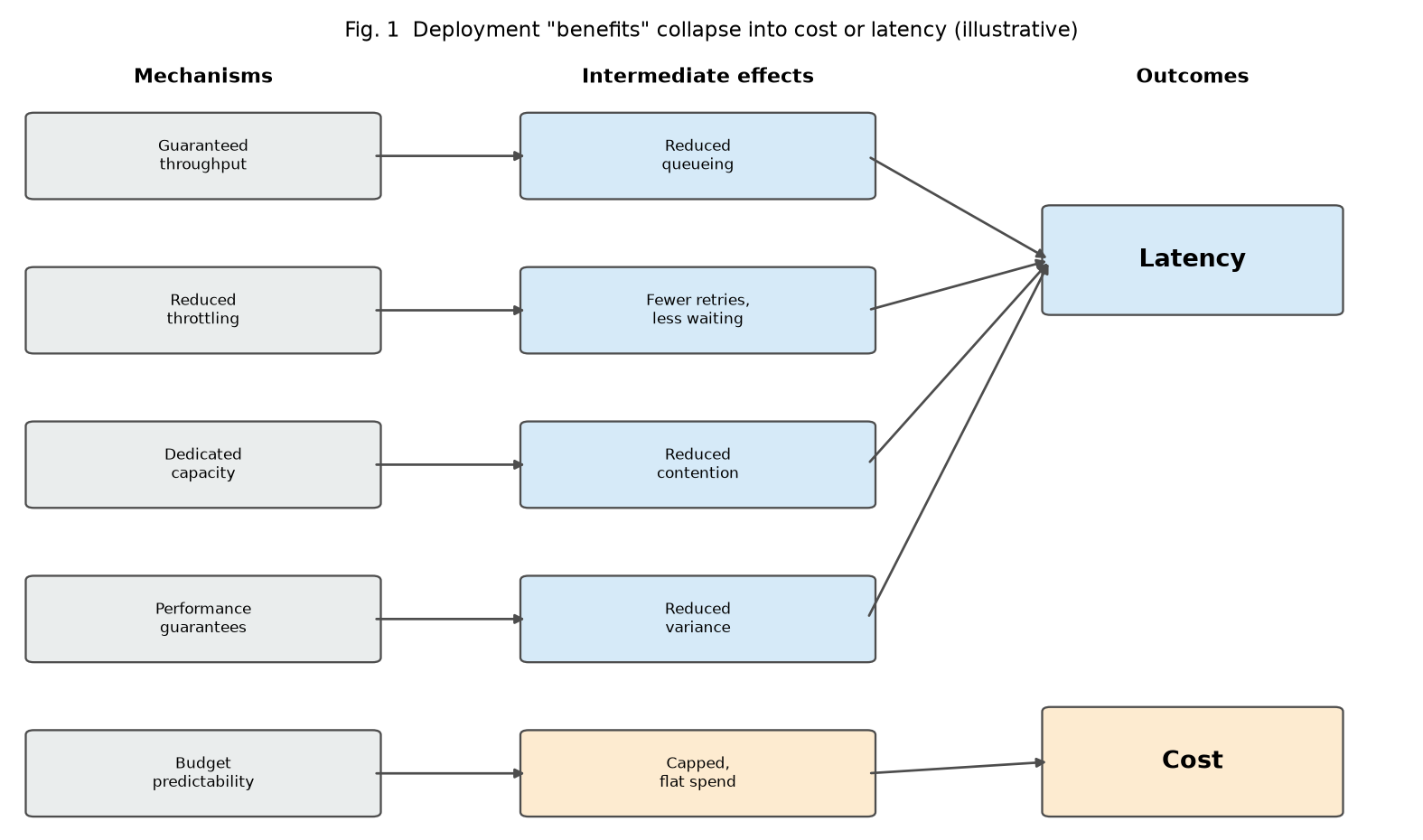}
  \caption{Deployment ``benefits'' that vendors commonly cite to justify a capacity choice are mechanisms acting on an intermediate variable (queueing, contention, retries, variance, capped spend) whose observable effect is one of two final outcomes: cost or latency. Illustrative.}
  \label{fig:collapse}
\end{figure}

Figure~\ref{fig:collapse} depicts this structure visually. Many mechanisms act on an intermediate variable (queueing, contention, retries, variance, or capped spend), and that intermediate variable shows up as cost or latency. We therefore take cost and latency as the decision axes and treat the remaining metrics as explanatory rather than as independent metrics requiring their own weight in the score.

One outcome needs careful handling: availability. A request that the provider rejects after exhausting every retry is lost functionality, and lost functionality is not obviously either cost or latency. We scope this with an assumption of successful completion (Section~\ref{sec:assumptions}): requests eventually succeed, whether the system serves them directly or falls back to on-demand. This assumption holds because production deployments of this kind typically have some retry or fallback path available, so outright, unrecoverable request loss is the exception rather than the rule. A deployment with no fallback path at all is the case where we'd need to revisit this assumption. The retry or fallback path is itself a latency mechanism, same as the reduction above: a retry is just additional waiting, so it shows up as latency before it shows up as anything else. Under the assumption as stated, temporary unavailability shows up as additional waiting (latency) and additional fallback usage (cost), and the two-axis reduction still holds. Settings with genuine hard request loss, where no fallback exists, are out of scope; we note them as future work rather than fold them in here.

\subsection{Cost parity and the primacy of latency}
\label{sec:parity}

How reserved and on-demand costs compare depends on utilization, workload shape, model choice, and volume: no single cost answer holds across every deployment. We make this precise with a short break-even argument, using the variables in Table~\ref{tab:parity-vars}.

\begin{table}[h]
\centering
\begin{tabular}{cl}
\toprule
Variable & Meaning \\
\midrule
$p$ & Effective on-demand price per token \\
$T$ & Throughput one reserved unit supplies \\
$M$ & Minutes in a billing month \\
$F$ & Monthly price of one reserved unit \\
$U \in (0,1]$ & Utilization: the fraction of reserved capacity actually used \\
\bottomrule
\end{tabular}
\caption{Variables used in the break-even derivation.}
\label{tab:parity-vars}
\end{table}

A reserved unit at utilization $U$ serves $UTM$ tokens per month. Buying those same tokens on demand would cost $p\,U\,T\,M$. Reserved is cheaper exactly when
\[
F \;\le\; p\,U\,T\,M
\quad\Longleftrightarrow\quad
U \;\ge\; U^{*} \;:=\; \frac{F}{p\,T\,M}.
\]
$U^{*}$ is the break-even utilization: the point where reserved and on-demand cost the same. Reserved is cheaper only above it.

This gives a simple test: $U^{*} > 1$ exactly when $F > p\,T\,M$. In plain terms, if the monthly reserved price is more than the on-demand cost of a fully utilized unit, no achievable utilization makes reserved the cheaper option. Reserved can still win on cost outright when $F$ is low or $T$ is high, so this isn't a universal rule. But in the regimes where it does not win on cost, a team has to justify a decision to reserve some other way, and in practice that way is almost always latency.

On-demand is generally cheaper, even at high, consistent usage. So choosing reserved usually means you're paying for latency rather than savings. Cost still matters here, mainly as a check on whether the latency gain is worth the premium. The framework formalizes this as a cost-weight parameter (Section~\ref{sec:framework}).

\FloatBarrier
\section{Formal Problem Statement}
\label{sec:problem}

\subsection{Deployment decision problem}

When deploying an AI system, teams choose between on-demand and reserved capacity. Teams need to measure that choice against the two things that actually drive it: cost and latency. Latency itself splits further: by which part of the request it measures (time-to-first-token, time-to-last-token, time-between-tokens) and by how the system behaves on an average request versus near peak load. Cost splits along a similar line: on-demand means paying per token used, while reserved means paying for an allocated amount of throughput regardless of whether a team uses all of it.

We put both cost and latency into one formula because they are not fully separate: latency has real economic effects (Section~\ref{sec:motivation}), so a general framework needs to account for both explicitly, rather than treating one as the real decision and the other as an afterthought.

Consider a workload and a finite set of candidate deployment options $\mathcal{D} = \{d_1, \dots, d_n\}$, for example on-demand or reserved at a given size. The framework extends to any finite set of options, including hybrid arrangements that reserve capacity for baseline demand and route overflow to on-demand (Section~\ref{sec:definitions}); this paper's examples focus on the two-option case for clarity. Each option $d_i$ has an expected monthly cost $C_i$ and a latency profile $\ell^{(m)}_{i,k}$ over one or more chosen latency metrics $m$ and percentiles $k$. For an already-running deployment, teams can measure these quantities directly; for a first-time or not-yet-deployed setting, they can instead estimate them from quoted pricing, benchmarking, or a comparable deployment. We want a deterministic rule that ranks the options under an explicit, stated preference and returns
\[
d^{*} = \arg\min_{d_i \in \mathcal{D}} S_i,
\]
where $d^{*}$ is the option the framework recommends and $S_i$ is its DecisionScore, previewed in Section~\ref{sec:definitions} and defined in full in Section~\ref{sec:framework}. Two things keep this practical. First, the choice set is small: we are selecting among a handful of commercial options, not optimizing over a continuous range. A common objection to weighted-sum scoring only applies to that continuous case, so it does not apply here. Second, all preference lives explicitly in the weights $(\delta, \alpha, \beta, \gamma)$ below; the framework learns nothing and hides nothing, so identical inputs always produce identical rankings.

\subsection{Definitions}
\label{sec:definitions}

\begin{description}[leftmargin=*,style=nextline]
  \item[Workload] The kind of request pattern the system needs to serve.
  \item[Deployment option] One possible way to serve the workload: on-demand (pay only for what you use, with no reserved commitment), reserved (capacity a team buys ahead of time, at a given size, for a fixed recurring cost), or hybrid (reserved capacity for baseline demand, on-demand for overflow).
  \item[Cost ($C_i$)] The expected monthly spend to serve the workload on option $d_i$.
  \item[Latency] How long a user waits for a response. We measure it with one chosen latency metric, or several combined, and apply the same choice consistently across the options we compare.
  \item[Chosen latency metrics ($m$)] The latency measure(s) we use in the comparison: time-to-first-token (TTFT), time-to-last-token (TTLT), end-to-end latency, time-between-tokens, or another explicitly stated metric. More than one may be in play at once, in which case $m$ ranges over the set $\mathcal{M}$ that we define in Section~\ref{sec:framework}. TTFT is our default single metric; TTLT is the natural second choice when full-response completion matters more than the first token.
  \item[Percentile ($k$)] $P50$ (typical experience), $P95$ (busy-period experience), $P99$ or $P99.9$ (tail, near-worst-case experience).
  \item[Latency profile] The set of percentile latencies for one deployment option, e.g., its $(P50, P95, P99)$ triple under a chosen metric.
  \item[Tail latency] The slowest end of the latency distribution; $P95$ or $P99$ usually capture it.
  \item[Utilization ($U$)] The fraction of reserved capacity that a team is actually using.
  \item[Break-even utilization ($U^{*}$)] The utilization at which reserved and on-demand cost the same (Section~\ref{sec:parity}).
  \item[Cost / latency normalization] Turning cost or latency into a comparable, unit-free number (Section~\ref{sec:normalization}).
  \item[SLO] A latency target that the system must meet.
  \item[Hard-SLO regime] The decision regime where latency must meet a fixed target; cost then decides only among the options that satisfy it (Section~\ref{sec:framework}).
  \item[Soft-preference regime] The decision regime where the framework blends cost and latency into one score rather than gating them by a fixed target; this is the framework's default (Section~\ref{sec:framework}).
  \item[DecisionScore ($S_i$)] The final scalar used to rank deployment options; lower is better. We preview it here and define it precisely in Section~\ref{sec:framework}.
  \item[Cost weight ($\delta$) / latency weight ($\alpha$)] How much cost and latency each matter in the decision; $\delta + \alpha = 1$.
  \item[Percentile weights ($\beta_k$)] How much weight each latency percentile carries; $\sum_k \beta_k = 1$.
  \item[Metric weights ($\gamma_m$)] How much weight each chosen latency metric carries when more than one is in play; $\sum_m \gamma_m = 1$. With a single metric, $\gamma_m = 1$.
  \item[Deterministic] Same inputs always produce the same result: no learned parameters, no stochastic search, fully auditable.
\end{description}

\subsection{Assumptions}
\label{sec:assumptions}

\begin{enumerate}[leftmargin=*]
  \item \textbf{Successful completion.} We assume requests eventually succeed, whether directly or through retry or on-demand fallback. This holds because the framework targets deployment settings where outright request loss is rare enough that we can model it as added latency or added cost rather than as a separate, unrecoverable outcome (Section~\ref{sec:collapse}).
  \item \textbf{Generalized, provider-agnostic environment.} The framework applies to reserved and on-demand capacity in general, not to one vendor's specific product. We use ``reserved'' and ``on-demand'' as acquisition modes, and mention a specific provider's terminology only as a concrete instance.
  \item \textbf{No proprietary data.} All numbers, examples, and figures in this paper are illustrative or generalized. The contribution is the reasoning structure, not a private empirical dataset.
  \item \textbf{Observable or estimable cost and latency.} Teams can either measure or reasonably estimate each option's cost and latency characteristics. If a deployment already exists, use measured values. If it does not yet exist, estimate from pricing, benchmarking, projected workload, or a comparable deployment. If a team cannot estimate cost or latency in a defensible way, the framework should abstain rather than force a score.
  \item \textbf{Discrete choice set.} Teams make the decision over a small, finite set of options. In practice, they select among a handful of practical commercial options, not solve a continuous optimization problem.
\end{enumerate}

\section{Consolidated Cost-Latency Decision Framework}
\label{sec:framework}

\begin{figure}[htbp]
  \centering
  \includegraphics[width=0.98\textwidth]{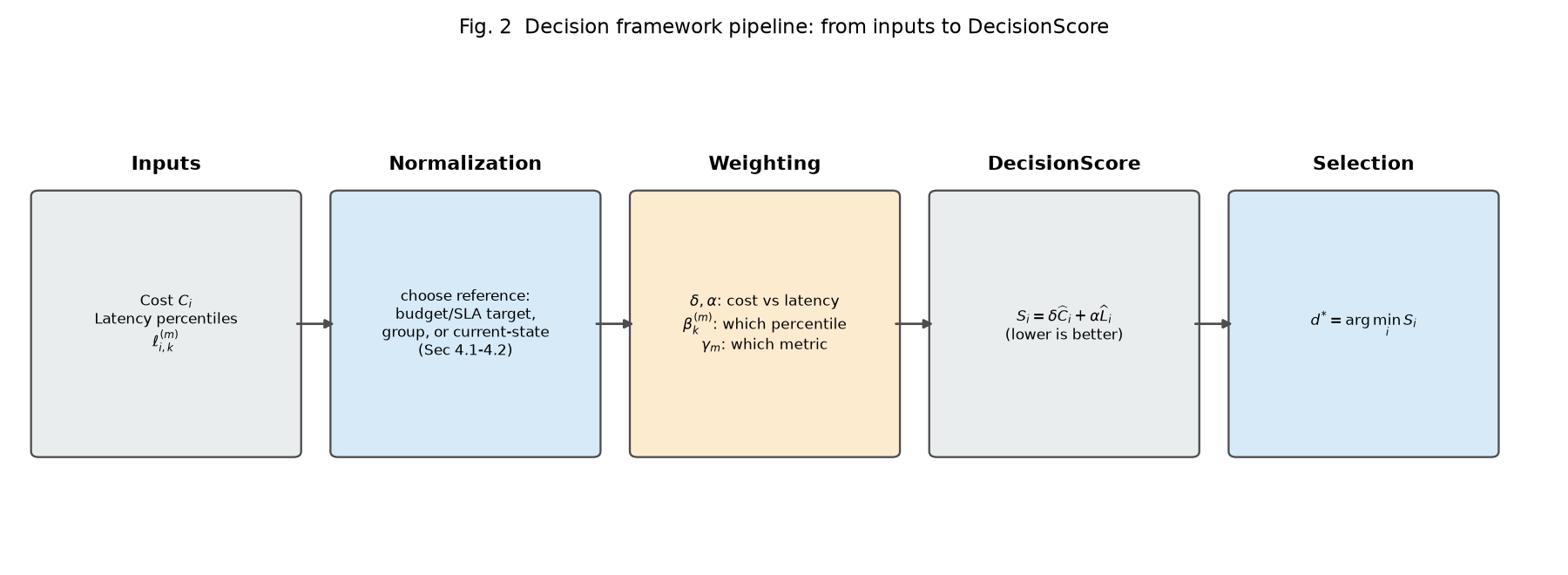}
  \caption{The decision framework as a pipeline. The framework normalizes cost and latency inputs against an explicit reference, combines them via cost-latency and percentile weights into a single DecisionScore, and selects the option minimizing that score.}
  \label{fig:pipeline}
\end{figure}

We measure cost in currency and latency in time. Before we can combine them, we normalize each into a plain, unit-free number against an explicit reference, combine them through two independent weight families, and reduce them to a single score, which we minimize to select a deployment. Figure~\ref{fig:pipeline}, at the end of Section~\ref{sec:latnorm}, summarizes this once we define both normalization steps below.

\subsection{Cost normalization}
\label{sec:normalization}

Raw dollars and raw milliseconds do not add together, so we first normalize cost against a reference $C_{\text{ref}}$:
\[
\Chat_i = \frac{C_i}{C_{\text{ref}}}.
\]
We use one of three references for $C_{\text{ref}}$, in order of preference:

\begin{itemize}[leftmargin=*]
  \item \textbf{Budget-relative} (primary), $C_{\text{ref}} = C_{\text{budget}}$: gives $\Chat_i \le 1$ exactly when option $i$ is within budget, so the term reads as ``fraction of the cost allowance consumed.''
  \item \textbf{Baseline-relative} (fallback when there is no budget), $C_{\text{ref}} = \min_j C_j$: the cheapest candidate scores $1.0$ and the rest are multiples of it.
  \item \textbf{Current-state-relative} (for migration decisions), $C_{\text{ref}} = C_{\text{current}}$: answers how much more or less expensive a candidate is than what is running today; a useful operational variant, not the paper's default, since it depends on an existing deployment.
\end{itemize}

Either way, $\Chat_i > 0$ and is unit-free. Apply the same reference to every option in one comparison. Mixing budget-relative cost for one candidate with baseline-relative cost for another makes the resulting scores incomparable, so fix the normalization choice once per decision and use it for every candidate in it.

\subsection{Latency normalization}
\label{sec:latnorm}

When an explicit latency target exists for the chosen latency metric $m$ (e.g., TTFT; Section~\ref{sec:definitions}), we normalize each percentile against its target $\tau^{(m)}_k$:
\[
\text{PercentileNorm}^{(m)}_{i,k} = \frac{\ell^{(m)}_{i,k}}{\tau^{(m)}_k}.
\]
A value at or below one means option $i$ meets its target at percentile $k$; above one means it misses the target, proportionally to the overshoot. When no precise target is available, we default to \textbf{candidate-relative} normalization,
\[
\text{PercentileNorm}^{(m)}_{i,k} = \frac{\ell^{(m)}_{i,k}}{\min_j \ell^{(m)}_{j,k}},
\]
where the fastest candidate at percentile $k$ scores $1.0$ and the rest are multiples of the best observed latency. This answers a relative question (which option is better, given the alternatives) rather than an absolute one (is this option good enough). As with cost, a \textbf{current-state-relative} variant, $\ell^{(m)}_{i,k} / \ell^{(m)}_{\text{current},k}$, is useful for migration decisions but is not the default. TTFT is our default latency metric because it is the most natural user-perceived quantity for interactive systems; you can substitute, or combine, TTLT, end-to-end latency, or time-between-tokens, as long as you use the same metric and the same normalization reference consistently across every option in the comparison.

\subsection{Percentile and metric composition}

For a single chosen latency metric $m$, let $\mathcal{K}^{(m)}$ denote the fixed set of percentiles for that metric, for example $\mathcal{K}^{(m)} = \{50, 95, 99\}$. Note that $k$ ranges over this set of percentile labels and is not a sequential index like $1, 2, 3, \dots$. Each label $k$ has its own PercentileNorm and its own paired weight $\beta^{(m)}_k$. The blended latency term for metric $m$ is
\[
\Lhat^{(m)}_i = \sum_{k \in \mathcal{K}^{(m)}} \beta^{(m)}_k \cdot \text{PercentileNorm}^{(m)}_{i,k}, \qquad \sum_{k \in \mathcal{K}^{(m)}} \beta^{(m)}_k = 1,\ \beta^{(m)}_k \ge 0.
\]
$\beta^{(m)}_{50}$ weighs the typical experience, $\beta^{(m)}_{95}$ weighs busy-period experience, and $\beta^{(m)}_{99}$ (or $\beta^{(m)}_{99.9}$) weighs tail, near-worst-case experience. This is the part of the framework that changes most across workloads, because different use cases care about different parts of the latency distribution.

The same pattern repeats one level up, across metrics, and we always use this second formula the same way, whether you choose one metric or several. Let $\mathcal{M}$ denote the set of latency metrics in play, for example $\mathcal{M} = \{\text{TTFT}\}$ or $\mathcal{M} = \{\text{TTFT}, \text{TTLT}\}$:
\[
\Lhat_i = \sum_{m \in \mathcal{M}} \gamma_m \cdot \Lhat^{(m)}_i, \qquad \sum_{m \in \mathcal{M}} \gamma_m = 1,\ \gamma_m \ge 0.
\]
With a single metric, $\gamma_m = 1$ trivially and $\Lhat_i = \Lhat^{(m)}_i$. With more than one metric, for example TTFT together with TTLT, $\gamma_m$ says how much each metric counts toward the blended latency term. The two weight layers answer two different questions independently: $\beta$ decides which percentile matters within one metric, and $\gamma$ decides which metric matters overall.

\subsection{DecisionScore}

The final score combines normalized cost and normalized latency:
\[
\boxed{\,S_i \;=\; \delta\,\Chat_i \;+\; \alpha\,\Lhat_i, \qquad \delta + \alpha = 1,\ \delta,\alpha \ge 0\,}
\]
with $d^{*} = \arg\min_i S_i$, lower is better. To explain, $\delta$ and $\alpha$ decide \emph{how much} cost versus latency matters overall; $\gamma_m$ decides \emph{which metric} matters, whether you use one or several; and $\beta^{(m)}_k$ decides \emph{which part of the latency distribution} matters within a metric. The constraint sets $\delta+\alpha=1$ and $\sum_{k \in \mathcal{K}^{(m)}} \beta^{(m)}_k = 1$ are independent of each other, so you can answer these questions separately. That is what keeps the score interpretable, instead of one big list of weights that doesn't separate the two questions. The score is deterministic: identical inputs always produce an identical ranking, with no learned parameters and no randomness.

This is also why the framework combines cost and latency into one score rather than treating them as two separate gates. A single weighted sum means an option that is truly bad on one axis can still take over the ranking, as long as neither weight is set to zero. A binary gate cannot do this: once it asks ``is latency acceptable, yes or no?'' and gets a yes, it stops looking and teams make many current deployment decisions this way: a latency gate followed by a cost comparison among whatever passes. A combined score keeps both axes live at once, instead of a binary gate that drops one axis the moment it clears a threshold. Can an extreme enough latency preference make the score ignore cost altogether? Section~\ref{ex:edge} works through this with numbers: the answer is no, so long as $\delta$ stays above zero.

When latency is a firm requirement rather than a preference, the more honest formulation is to treat it as a constraint: minimize cost subject to meeting the tail target,
\[
d^{*} = \arg\min_{d_i \in \mathcal{F}} C_i, \qquad \mathcal{F} = \{d_i : \ell_{i,k} \le \tau_k\ \forall k\}.
\]
In plain terms, $\mathcal{F}$ is just the set of candidates that meet every latency target; among those, pick the cheapest. If no option satisfies every target, i.e.\ $\mathcal{F} = \varnothing$, we fall back to the option that comes closest to meeting every target, $\arg\min_i \Lhat_i$, and flag it as not meeting the stated requirement. Use this constraint form when latency is a genuine hard requirement and cost should still decide among whatever passes it; use the soft blend above when the preference is real but not absolute.

\subsection{Weight selection guidance}

Choosing $\delta$, $\alpha$, and $\beta$ is a judgment call. The framework does not remove that judgment; it just makes it explicit. One reproducible way to structure it is a small importance rubric, offered here as optional guidance rather than a required part of the framework: score each dimension on a fixed 1-5 scale based on observable workload properties, then normalize the scores into weights.

\begin{itemize}[leftmargin=*]
  \item \textbf{Cost vs.\ latency ($\delta,\alpha$).} Score cost sensitivity $c$ and latency sensitivity $l$ in $\{1,\dots,5\}$, based on budget sensitivity, user-facing interactivity, and business harm from delay. Set $\delta = c/(c+l)$ and $\alpha = l/(c+l)$.
  \item \textbf{Percentile weights ($\beta$).} Score how much the workload cares about typical, busy-period, and tail latency as $s_{50}, s_{95}, s_{99} \in \{1,\dots,5\}$, then normalize, e.g.\ $\beta_{50} = s_{50}/(s_{50}+s_{95}+s_{99})$.
  \item \textbf{Metric weights ($\gamma$).} If multiple latency metrics are in play, the same scoring-and-normalizing pattern produces $\gamma_m$.
\end{itemize}

None of this makes a particular set of weights universally correct. Teams are free to set weights however they want. The rubric is offered only as one reproducible policy, so a chosen weighting is explainable rather than ad hoc. If latency is a hard requirement rather than a preference, use the constraint regime above instead of tuning $\alpha$.

\subsection{Summary of inputs}
\label{sec:inputs-summary}

The preceding subsections introduce each input as it becomes relevant. Table~\ref{tab:inputs-summary} collects all of them in one place, so a team applying the framework can see everything it needs to supply at a glance.

\begin{table}[h]
\centering
\begin{tabularx}{\linewidth}{@{}l>{\raggedright\arraybackslash}X>{\raggedright\arraybackslash}X@{}}
\toprule
Symbol & Meaning & Where it comes from \\
\midrule
$\delta,\alpha$ & Cost weight, latency weight & Weight selection guidance (Section~\ref{sec:framework}) \\
$\beta^{(m)}_k$ & Percentile weight, per metric $m$ & Weight selection guidance (Section~\ref{sec:framework}) \\
$\gamma_m$ & Metric weight, when multiple metrics are used & Weight selection guidance (Section~\ref{sec:framework}) \\
$C_i$ & Expected monthly cost of option $d_i$ & Measured or estimated (Section~\ref{sec:definitions}) \\
$C_{\text{ref}}$ & Cost normalization reference & Budget, cheapest candidate, or current state (Section~\ref{sec:normalization}) \\
$\ell^{(m)}_{i,k}$ & Latency of option $d_i$, metric $m$, percentile $k$ & Measured or estimated (Section~\ref{sec:definitions}) \\
$\tau^{(m)}_k$ & Latency target, metric $m$, percentile $k$ & An SLO, if one exists (Section~\ref{sec:latnorm}) \\
\bottomrule
\end{tabularx}
\caption{Every input the framework needs. The first three rows are weights a team chooses; the last four are raw cost and latency data, either measured from a running deployment or estimated from pricing and benchmarking.}
\label{tab:inputs-summary}
\end{table}

\FloatBarrier
\section{Framework Analysis}
\label{sec:analysis}

This section fixes an illustrative two-option setup, one reserved candidate and one on-demand candidate, and sweeps the framework's parameters to see how the preferred option moves. All numbers here are illustrative, meant to show the shape of the boundary rather than match any vendor's real pricing.

\subsection{Cost-dominant workloads}

When $\delta$ is large and percentile weight sits on $\beta_{50}$, the score tracks cost closely and tolerates a heavy tail. This fits batch processing, offline jobs, and low-urgency internal tooling, where a slower worst case is acceptable if the typical case is fine and the price is right. On-demand tends to win here unless utilization is high enough that reserved becomes cost-favorable on its own terms. The batch inference example in Section~\ref{ex:batch} works through this case with numbers.

\subsection{Latency-dominant workloads}

When $\alpha$ is large, and correspondingly $\delta$ is small, with percentile weight sitting on $\beta_{95}$ or $\beta_{99}$, busy-period and tail behavior governs the score. This fits chat applications, agents, and other interactive workloads, where users feel the slow requests even if the typical request is fast. Reserved capacity can win here even at a real cost premium, because the premium is buying tail stability, not savings, though an extreme enough premium can still make on-demand win even at very high $\alpha$ (Section~\ref{ex:edge}). The interactive assistant example in Section~\ref{ex:interactive} works through the ordinary case with numbers.

\subsection{Neutral-dominant workloads}

Between those two extremes sits the case where both cost and latency matter a lot, and neither the cheapest option nor the fastest option wins automatically. This is probably the most realistic case for production systems: there's a real budget constraint and real user-experience pressure at the same time, so cost-only or latency-only reasoning each miss something. Here $\delta$ and $\alpha$ sit closer together, with moderate weight on $\beta_{95}$ and $\beta_{99}$, and the framework earns its keep because informal reasoning is weakest in this middle ground. The internal productivity example in Section~\ref{ex:internal} is this case: the two options are close enough on both axes that an explicit score, not intuition, is what breaks the tie.

\subsection{Impact of the cost-latency weights}

\begin{figure}[htbp]
  \centering
  \includegraphics[width=0.7\textwidth]{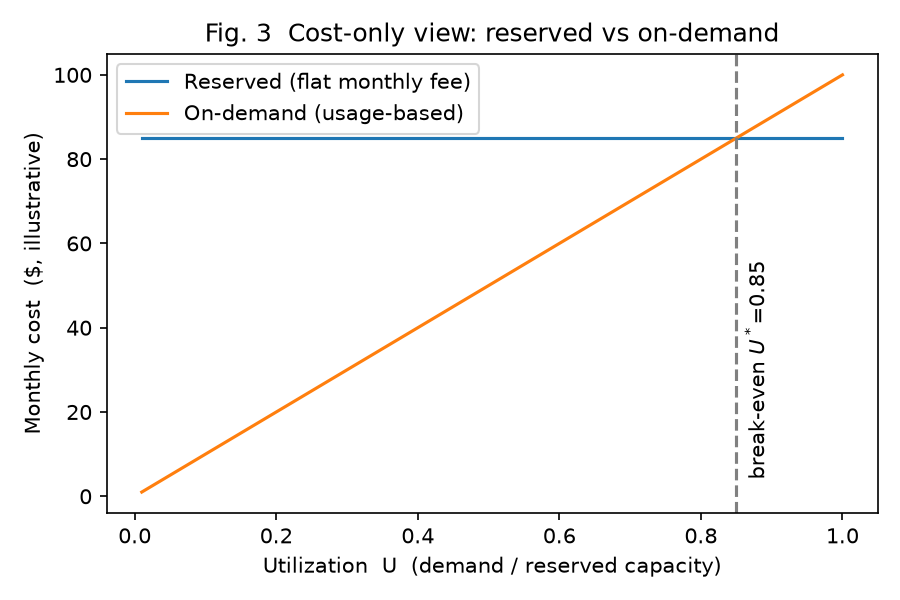}
  \caption{Illustrative. Cost as a function of utilization for a flat-rate reserved option versus a usage-priced on-demand option. The crossover defines the cost-only break-even utilization $U^{*}$.}
  \label{fig:breakeven}
\end{figure}

\begin{figure}[htbp]
  \centering
  \includegraphics[width=0.75\textwidth]{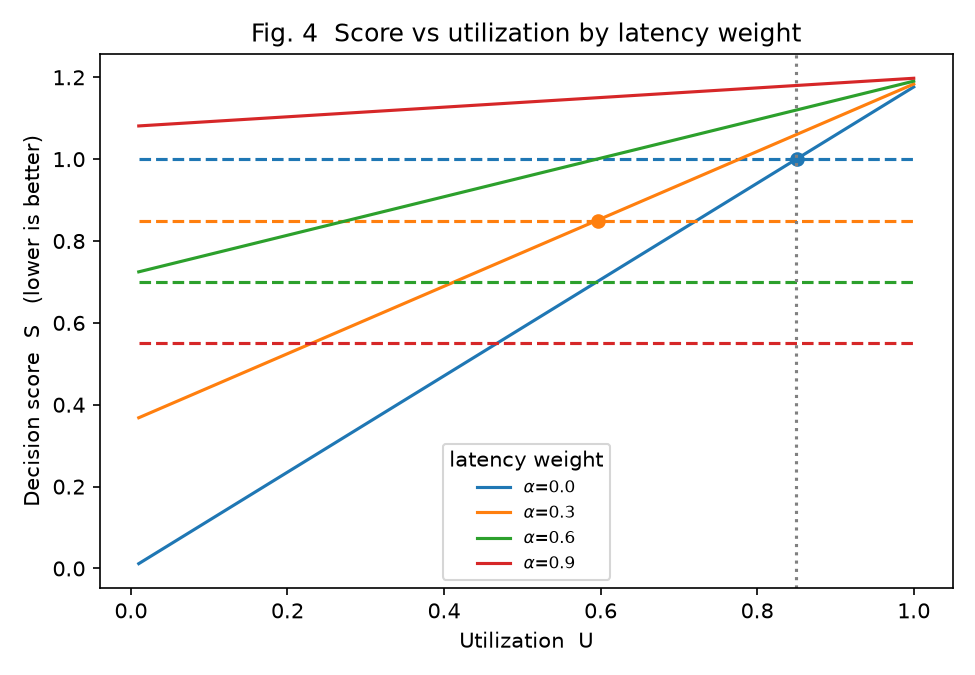}
  \caption{Illustrative. DecisionScore versus utilization for several latency weights $\alpha$. Increasing $\alpha$ lowers the reserved option's score and shifts the crossover below the cost-only break-even. Solid lines are on-demand, dashed are reserved, and dots mark the crossover.}
  \label{fig:score}
\end{figure}

\begin{figure}[htbp]
  \centering
  \includegraphics[width=0.75\textwidth]{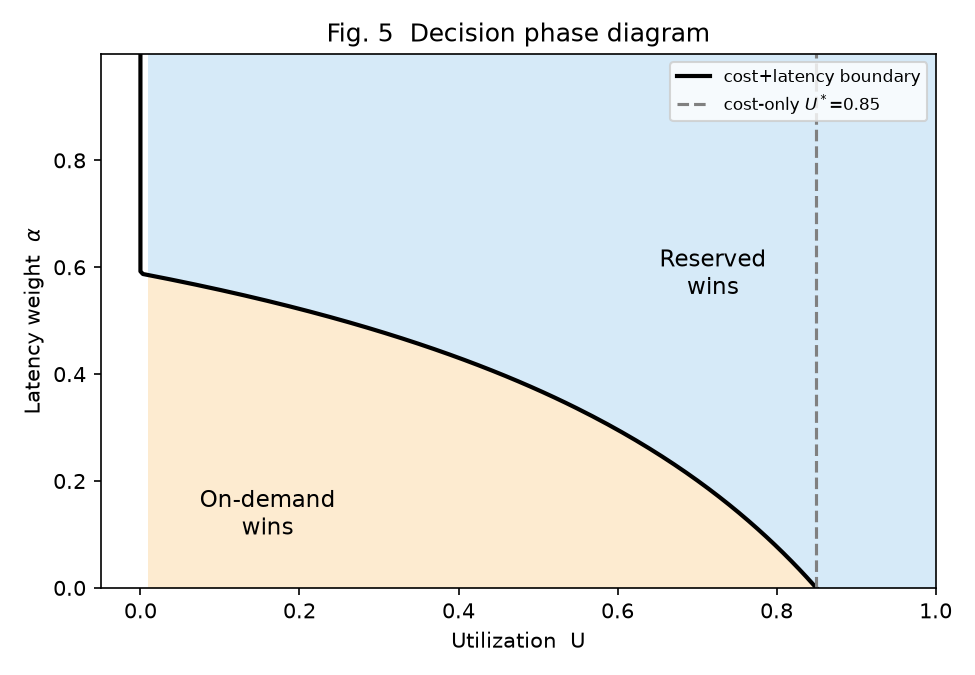}
  \caption{Illustrative. Selection map over utilization and latency preference $\alpha$. The cost-only break-even (dashed) is a vertical line; once you weight latency, the true decision boundary (solid) bends left, enlarging the region where reserved capacity wins. The framework reduces to the cost break-even exactly when $\alpha=0$.}
  \label{fig:phase}
\end{figure}

Figure~\ref{fig:breakeven} shows the cost-only view: reserved cost is flat, on-demand cost rises with utilization, and the two cross at the cost-only break-even $U^{*}$. Figure~\ref{fig:score} extends this to the full score for several values of $\alpha$ (with $\delta = 1-\alpha$ shrinking correspondingly as $\alpha$ grows). At $\alpha = 0$ ($\delta=1$, cost-only), the crossover sits exactly at $U^{*}$, recovering the cost-only view. As $\alpha$ increases and $\delta$ shrinks, the reserved option's score drops / gains appeal because it is buying better latency, and the crossover moves left, meaning reserved becomes preferable at a lower utilization than pure cost reasoning would suggest. Figure~\ref{fig:phase} makes this a phase diagram over utilization and $\alpha$ jointly: the region between the cost-only break-even and the actual cost-latency boundary is the region where a cost-only analysis says on-demand, but the consolidated framework says reserve. That gap, and its dependence on how much latency preference a team states, is the central quantitative finding of this paper.

\subsection{Impact of the percentile weights}

\begin{figure}[htbp]
  \centering
  \includegraphics[width=0.75\textwidth]{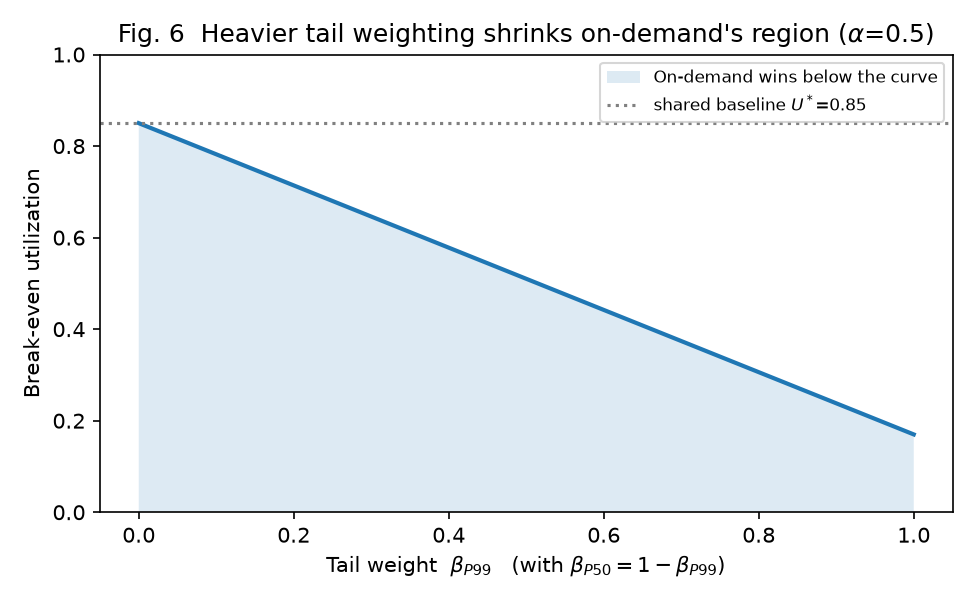}
  \caption{Illustrative. Effect of percentile weighting on the break-even utilization at fixed latency preference ($\alpha=0.5$). Shifting weight toward $P99$ raises the on-demand option's normalized latency and contracts the utilization range over which it wins.}
  \label{fig:tail}
\end{figure}

Cost and latency preference are not the whole story: which part of the latency distribution matters also moves the decision, independently of $\alpha$. Figure~\ref{fig:tail} holds $\alpha$ fixed and shifts weight from $\beta_{50}$ toward $\beta_{99}$. Because a shared, contended pool typically has a worse tail than a dedicated one even when its median is competitive, tail-heavy weighting substantially shrinks the utilization range over which teams prefer on-demand, though not necessarily to zero: in Figure~\ref{fig:tail}, that range contracts from the cost-only break-even $U^{*}=0.85$ down to roughly $0.17$ as $\beta_{99}$ goes from $0$ to $1$, without vanishing entirely. Two deployments with identical cost and identical overall latency preference can therefore land on different decisions depending only on whether they care about the typical case or the worst case. That's the separation the $\beta$ weights are meant to expose.

\subsection{Utilization and break-even, revisited}

Putting the last two subsections together: the cost-only break-even is just a special case of the framework, recovered exactly at $\alpha=0$. Once a workload states any latency preference, the boundary bends toward reserved as $\alpha$ grows and as percentile weight shifts toward the tail. What used to look like anecdotal, latency-driven exceptions to the cost-only break-even becomes something visible and quantifiable instead.

\subsection{Sensitivity figures}

We collect the four figures referenced above here, rather than split them across the preceding subsections, so you can read the cost-only view, the two weight sweeps, and the phase diagram side by side as one set.

\FloatBarrier
\section{Worked Example Scenarios}
\label{sec:examples}

The following four scenarios are illustrative and provider-agnostic; we use no company-specific data anywhere in this paper. Three of the four use TTFT as the latency metric; the batch example (Section~\ref{ex:batch}) uses TTLT instead, since full-response completion time matters more than the first token for an offline job. All latencies are in milliseconds. Together they exercise all three normalization regimes from Section~\ref{sec:normalization}: goal-relative (Sections~\ref{ex:batch} and~\ref{ex:edge}), group-relative (Section~\ref{ex:internal}), and current-state-relative (Section~\ref{ex:interactive}).

\subsection{Batch inference: Cost-dominant}
\label{ex:batch}

Nightly document summarization (TTLT), with a monthly budget of \$10{,}000 and latency targets $\tau_{50}=4000$ms, $\tau_{95}=7000$ms, $\tau_{99}=12000$ms. Batch jobs are cost-sensitive and tolerate a slow tail, so we set $\delta=0.8$, $\alpha=0.2$, and, because only the typical case really matters here, median-weighted percentiles $\beta_{50}=0.7$, $\beta_{95}=0.2$, $\beta_{99}=0.1$. On-demand costs \$8{,}000 ($\Chat=0.80$) with latency $(2000, 5000, 10000)$ms, giving $\Lhat = 0.58$. Reserved costs \$11{,}000 ($\Chat=1.10$) with latency $(1500, 3000, 5000)$ms, giving $\Lhat = 0.39$. The scores are
\[
S_{\text{OD}} = 0.8(0.80) + 0.2(0.58) = 0.76, \qquad S_{\text{R}} = 0.8(1.10) + 0.2(0.39) = 0.96.
\]
On-demand wins. Cost dominates the score here, and the median-weighted latency term tolerates on-demand's heavier tail.

\subsection{Internal productivity: Neutral-dominant}
\label{ex:internal}

An employee assistant (TTFT) that handles search, drafting, and daily internal work, where neither cost nor latency clearly dominates. Because both a budget and user experience matter here, we set $\delta=0.5$, $\alpha=0.5$, and, since employees notice both ordinary and busy-period slowness, $\beta_{50}=0.3$, $\beta_{95}=0.4$, $\beta_{99}=0.3$, normalized against the cheapest and fastest candidates in the group. On-demand costs \$9{,}000, the cheapest option, so $\Chat_{\text{OD}}=1.00$; reserved costs \$11{,}700, so $\Chat_{\text{R}}=1.30$. Latencies are $(900,1800,2600)$ms for on-demand and $(700,1300,2000)$ms for reserved, and reserved is fastest at every percentile, so $\Lhat_{\text{R}}=1.00$ and
\[
\Lhat_{\text{OD}} = 0.3\!\left(\tfrac{900}{700}\right) + 0.4\!\left(\tfrac{1800}{1300}\right) + 0.3\!\left(\tfrac{2600}{2000}\right) = 1.33.
\]
The scores are $S_{\text{OD}} = 0.5(1.00)+0.5(1.3296) = 1.16$ and $S_{\text{R}} = 0.5(1.30)+0.5(1.00) = 1.15$. Reserved wins narrowly. This is the regime the framework targets: neither option wins outright on either axis alone, and an explicit score is what breaks a near-tie that informal reasoning would otherwise argue about indefinitely.

\subsection{Interactive assistant: Latency-dominant}
\label{ex:interactive}

A customer-facing chat assistant (TTFT). We evaluate it as a migration off an existing on-demand deployment, so we normalize both cost and latency against the current implementation. Customer-facing chat is the case where users feel the tail and a cost premium is worth paying to fix it, so we set a low cost weight $\delta=0.2$, a high latency weight $\alpha=0.8$, and tail-weighted percentiles $\beta_{50}=0.2$, $\beta_{95}=0.3$, $\beta_{99}=0.5$. The current on-demand deployment costs \$20{,}000 ($\Chat=1.00$ by construction) with latency $(500,1500,3000)$ms, so $\Lhat_{\text{OD}}=1.00$. A reserved candidate costs \$28{,}000 ($\Chat=1.40$) with latency $(450,900,1200)$ms, giving
\[
\Lhat_{\text{R}} = 0.2\!\left(\tfrac{450}{500}\right) + 0.3\!\left(\tfrac{900}{1500}\right) + 0.5\!\left(\tfrac{1200}{3000}\right) = 0.56.
\]
The scores are $S_{\text{OD}} = 0.2(1.00)+0.8(1.00) = 1.00$ and $S_{\text{R}} = 0.2(1.40)+0.8(0.56) = 0.73$. Reserved wins, even though it costs 40\% more. This example compresses the paper's thesis: the extra spend is buying the tail.

\subsection{Edge case: An extreme cost premium overrides latency preference}
\label{ex:edge}

A latency-sensitive workload (TTFT) where a reserved quote comes back at a steep premium over on-demand. This is a real situation for a small workload whose actual throughput need is a small fraction of the smallest reserved tier a provider sells, since that tier is sized for a much larger customer. We deliberately push $\alpha$ almost as high as it goes, $\delta=0.05$, $\alpha=0.95$, with heavily tail-weighted percentiles $\beta_{50}=0.1$, $\beta_{95}=0.2$, and $\beta_{99}=0.7$, to ask a direct question: can latency preference alone justify \emph{any} price? Budget \$500, targets $\tau_{50}=800$ms, $\tau_{95}=1500$ms, $\tau_{99}=1800$ms. On-demand costs \$100 ($\Chat=0.20$) with latency $(800,2200,4500)$ms, giving $\Lhat=2.14$. Reserved costs \$20{,}000, a 200-times premium ($\Chat=40.00$), with latency $(700,1000,1200)$ms, giving $\Lhat=0.69$, better at every single percentile. The scores are
\[
S_{\text{OD}} = 0.05(0.20) + 0.95(2.1433) = 2.05, \qquad S_{\text{R}} = 0.05(40.00) + 0.95(0.6875) = 2.65.
\]
On-demand wins decisively, despite $\alpha=0.95$ and reserved's uniformly better latency. This answers the question we posed in Section~\ref{sec:framework}: no, latency preference alone can't override an extreme enough cost premium, as long as $\delta$ stays strictly positive. The framework does not need a special case for this; the ordinary formula already produces the intuitive answer once the cost ratio is large enough.

\section{Discussion}
\label{sec:discussion}

\subsection{What the framework captures}

The framework's job is to make a trade-off explicit for a specific workload: how much cost matters against how much latency matters, and within latency, which part of the distribution and which metric to use. The intuition underneath it is simple: slow latency can lead directly to lost dollars, through lost customers, productivity, or both, so it made sense to combine cost and latency into one number rather than argue about them separately. Because that trade-off varies from one use case to the next, we wanted every layer of the framework to be customizable: the cost reference, the latency metric, the percentile weights, and the cost-latency weights. For instance, a deployment that cares about TTLT instead of TTFT can just use TTLT without changing the shape of the score. The goal throughout was for the framework to be customizable across use cases but deterministic within any one use case once a team sets its weights.

\subsection{Benefits of a deterministic score}

A deterministic score offers concrete benefits. It is repeatable: the same inputs always produce the same ranking, so two teams working from the same data and the same stated weights will not disagree. It is explainable: you can trace a result directly to $\Chat$, $\Lhat$, $\delta$, $\alpha$, and $\beta$, rather than defend it with something like ``this one feels faster.'' And it keeps preferences explicit rather than implicit, because a lot of deployment arguments are really disagreements about unstated weights, not about the underlying numbers.

\subsection{Limitations}

The DecisionScore is a weighted sum of two objectives. It's simple by design, chosen for determinism and explainability over raw optimization power. Blending percentiles linearly is pragmatic and interpretable, but it is not the most statistically principled way to measure tail risk; more sophisticated tail measures exist, and we leave them to future work. Cost and latency inputs must be observable or estimable for every option under comparison. For an option that does not yet exist, that means quoted pricing plus a projected workload for cost, and benchmarking or a comparable deployment for latency. If neither is defensible, the framework should abstain rather than manufacture a score. Finally, this is a framework paper, not a production deployment study. We provide analytical derivations, worked examples, and a synthetic sensitivity study. Broader empirical validation is future work, not something we claim here.

\subsection{Future work}

A few directions seem most useful to pursue next. The most immediate is a more structured, possibly data-driven way to help teams choose weights, rather than relying on the rubric in Section~\ref{sec:framework} alone. The priority is $\delta$ and $\alpha$, which decide how much cost and latency matter overall; $\beta$ and $\gamma$, which decide which percentiles and metrics matter within latency, are secondary. A conditional-value-at-risk-based tail term is a more principled alternative to the linear percentile blend and is worth exploring on its own. Empirical validation against real deployment telemetry, rather than synthetic sensitivity analysis, would meaningfully strengthen the claims we make here. A direct comparison of TTFT-based results against TTLT-based results across different workload types would show how much the choice of default metric actually changes outcomes in practice. Adding confidence levels to inputs would let us treat measured data and estimated data as different strengths of evidence instead of equally strong. And it is worth examining whether we can add additional axes, such as availability under genuine hard request loss or output quality, without breaking the two-axis reduction that motivates the rest of the paper.

\section{Related Work}
\label{sec:related}

Prior work largely optimizes \emph{how to serve} a model given service-level objectives (batching, prefill/decode disaggregation, GPU-fleet sizing), assuming control of the serving stack. We address the complementary, higher-level decision of \emph{which capacity mode to acquire}, from the point of view of a consumer of a managed inference endpoint who cannot alter the serving internals.

\subsection{LLM serving systems and latency metrics}

Systems research has rapidly improved LLM inference within a serving stack. vLLM's PagedAttention improved memory management and throughput~\citep{kwon2023vllm}. A second wave targets the throughput-latency tension directly using now-standard streaming metrics, time-to-first-token and time-per-output-token (TPOT, what we call time-between-tokens in Section~\ref{sec:definitions}): DistServe disaggregates prefill and decoding to maximize goodput under TTFT/TPOT constraints~\citep{zhong2024distserve}; Sarathi-Serve uses chunked prefill to tame the throughput-latency trade-off~\citep{agrawal2024sarathi}. This body of work establishes TTFT and percentile SLOs as the right latency vocabulary, which we adopt directly, but it operates one level below our problem: it decides how to run given hardware, not which commercial capacity mode to buy.

\subsection{Cloud resource provisioning: Reserved versus on-demand}

The reserved-versus-on-demand trade-off predates LLMs. Wang et al.\ study its online form: with no advance knowledge of future demand, they give deterministic and randomized algorithms for dynamically combining reserved and on-demand instances, each provably within a constant factor of the cost an optimal offline algorithm would achieve with perfect foresight~\citep{wang2013reserve}. That analysis is cost-centric and dynamic. Our Section~\ref{sec:parity} break-even derivation addresses the same trade-off in a simpler, static setting, but we argue that for LLM inference the latency consequences of the choice are first-order: teams need to evaluate them together with cost, not defer them to a separate analysis.

\subsection{Cost- and SLO-aware inference provisioning}

Closest to this paper are works that fold cost and service-level objectives into provisioning decisions. A queueing-theory-based fleet simulator sizes a minimum-cost GPU fleet meeting a tail TTFT SLO~\citep{fleetsim2026}. Closer still, recent work on concurrency-aware cost estimation shows that a latency SLA is not free; it acts as a price that pins the achievable load and, through it, the cost per token~\citep{beyondpertoken2026}. These works answer ``what fleet meets my SLO most cheaply'' for an operator who provisions hardware directly. Our contribution sits one level up: a provider-agnostic decision score over a small set of commercial acquisition modes for a managed endpoint, aiming at explainability and preference expression rather than fleet optimization.

\subsection{Tail latency}

Our emphasis on the latency tail follows the long-standing observation that in shared, scaled systems the tail, not the mean, governs user-perceived responsiveness~\citep{deanbarroso2013tail}. This motivates the percentile-weighted latency term directly, and the option to weight $P99$ or $P99.9$ heavily for interactive and mission-critical workloads.

\subsection{Multi-objective decision frameworks}

Combining competing objectives into one score is the subject of multi-objective optimization more broadly. We adopt the weighted-sum method~\citep{marler2004survey}, the simplest and most transparent aggregator. This trades some optimization power for determinism and interpretability, an acceptable trade in our discrete setting. The $\varepsilon$-constraint and lexicographic alternatives exist and are worth naming; we adopt a constraint-based formulation for the hard-SLO regime in Section~\ref{sec:framework}. A more principled tail-aware aggregation than a linear percentile blend, such as conditional value-at-risk, is a natural extension that we leave to future work.

\subsection{Vendor documentation}

Reserved-throughput products with an explicit latency target exist across providers, showing that this pattern isn't specific to one vendor~\citep{azureptu,azureptubill,bedrockpt}. We use this terminology only as a concrete instance; the framework itself makes no vendor-specific assumptions.

\section{Conclusion}

Most of the numbers teams use to evaluate LLM deployment strategies boil down to two things: cost and latency. And latency, not savings, is usually what actually justifies choosing reserved capacity. On that basis, we proposed a consolidated, configurable framework that combines normalized cost with a percentile-weighted latency term into a single, explainable DecisionScore, which we present in both a soft-preference and a hard-SLO regime. The framework gives teams a common, explicit structure for expressing deployment preferences and comparing options under a stated normalization policy, rather than prescribing one universally correct choice. We showed, analytically and through four worked examples, that an explicit latency preference can shift the decision toward reserved capacity well before the pure-cost break-even point arrives. One of those examples is an edge case where an extreme cost premium overrides even a strong latency preference. This shift is the part of the reasoning that teams usually make informally and inconsistently today. Hopefully this gives teams a common structure for a decision that's currently made in inconsistent, hard-to-compare ways.

\bibliographystyle{plainnat}
\bibliography{references}

\end{document}